\pdfoutput=1
\documentclass[twocolumn,twocolappendix,raggedbottom,amsmath]{aastex702}
\shorttitle{\textnormal{\textit{Roman}} Characterization of C/2024 R4}
\shortauthors{Bolin et al.}
\journalinfo{Preprint}
\newcommand{\afr}{\ensuremath{Af\rho}}
\newcommand{\as}{\ensuremath{^{\prime\prime}}}
\newcommand{\us}{\ensuremath{\mu{\rm Jy}}}

\newcommand{\fref}[1]{Figure~\ref{#1}}
\newcommand{\ms}{\ensuremath{\mathrm{m\,s^{-1}}}}
\begin{document}
\hypersetup{pdftitle={Roman Space Telescope Characterization of Distant Activity in Comet C/2024 R4 (PANSTARRS) at 5.3 au},pdfauthor={Bryce T. Bolin et al.},pdfsubject={Preprint}}
\title{\resizebox{.995\textwidth}{!}{\textit{Roman Space Telescope} Characterization of Distant Activity in Comet C/2024 R4 (PANSTARRS) at 5.3 au}}

\correspondingauthor{Bryce T. Bolin}
\author[orcid=0000-0002-4950-6323]{Bryce T. Bolin}
\affiliation{Eureka Scientific, Inc., 2452 Delmer Street, Suite 100, Oakland, CA 94602-3017, USA}
\email[show]{bolin.astro@gmail.com}
\author[orcid=0000-0001-7357-0889]{Argyro Sasli}
\affiliation{Minnesota Institute for Astrophysics, School of Physics and Astronomy, University of Minnesota, Minneapolis, MN 55455, USA}
\email{}
\author[orcid=0000-0003-4780-4105]{Emma T. Chickles}
\affiliation{MIT Kavli Institute for Astrophysics and Space Research, Massachusetts Institute of Technology, Cambridge, MA 02139, USA}
\email{}
\author[orcid=0000-0003-2242-0244]{Ashish A. Mahabal}
\affiliation{Center for Data-Driven Discovery, California Institute of Technology, Pasadena, CA 91125, USA}
\email{}
\author[orcid=0009-0009-7000-8343]{Antoine Le Calloch}
\affiliation{Minnesota Institute for Astrophysics, School of Physics and Astronomy, University of Minnesota, Minneapolis, MN 55455, USA}
\email{}
\author[orcid=0000-0002-8262-2924]{Michael W. Coughlin}
\affiliation{Minnesota Institute for Astrophysics, School of Physics and Astronomy, University of Minnesota, Minneapolis, MN 55455, USA}
\email{}
\author[orcid=0009-0003-8927-2140]{David DePalma}
\affiliation{MIT Kavli Institute for Astrophysics and Space Research, Massachusetts Institute of Technology, Cambridge, MA 02139, USA}
\email{}
\author[orcid=0000-0002-2598-0514]{Andr\'es Alejandro Plazas Malag\'on}
\affiliation{SLAC National Accelerator Laboratory, Menlo Park, CA 94025, USA}
\affiliation{Kavli Institute for Particle Astrophysics and Cosmology, Stanford University, Stanford, CA 94305, USA}
\email{}

\begin{abstract}
We present \textit{Roman Space Telescope} observations of comet C/2024 R4 (PANSTARRS) with F146 ($\lambda_{\rm eff}=1361$~nm) on 2026 November 3 at 5.27 au from the Sun. At R4's distance of 5.15 au from \textit{Roman}, the $0.204\as$ resolution corresponds to 760 km. At $3\sigma$, the mean coma width perpendicular to the tail is $17.3\as$ (64,500 km). Using a Monte Carlo dust model, we infer a mean dust mass-loss rate of $237\pm23\;{}^{+50}_{-20}$~kg s$^{-1}$ over the 150 days before the observations, assuming a dust grain density of 1~g~cm$^{-3}$ and an effective dust albedo of 0.04 at a phase angle of $11^\circ$. The area-weighted median grain radius and ejection speed were $107\pm7\;{}^{+31}_{-12}~\mu$m and $2.65\pm0.04\;{}^{+0.14}_{-0.33}$~\ms. Most of the modeled outer tail flux comes from grains released at 7--9 au, where the inferred dust loss favors CO$_2$ or CO sublimation over water sublimation. Subtracting the modeled coma gives a nucleus radius upper limit of $6.8^{+0.6}_{-0.4}$~km for a geometric albedo of 0.04 at zero phase angle. We estimate that \textit{Roman} could detect $\sim$100 comets beyond 5~au over five years, including future discoveries, and observe $\sim$30 of them on dates at least 30 days apart. Regular \textit{Roman} monitoring of distant comets can test how volatile content shapes their activity as they approach the Sun.
\end{abstract}

\section{Introduction}\label{sec:intro}
Gas released by sublimating ice can lift dust from a comet's surface. The volatility of the ice helps determine how far from the Sun a coma can form \citep{MS04}. H$_2$O sublimation drives many comets within a few au of the Sun but declines steeply with distance.

Comet C/2017 K2 (PANSTARRS, hereafter K2) had a dust coma at 23.7~au, where water ice sublimates too slowly to explain the activity \citep{Jewitt17}. \citet{Meech17} showed that sublimation of a hypervolatile such as CO could explain K2's brightening. Spectroscopy at large distances can reveal other volatiles while water production is weak. \citet{Yang21} detected CO in K2 at 6.72~au.

Near Jupiter's orbit, CO$_2$ sublimation or gas released as amorphous water ice crystallizes can also drive activity \citep{Prialnik04,Womack17}. Larger nuclei offer more surface area for sublimation but exert stronger gravity on escaping grains \citep{Jewitt19}.

To test which ices could have lifted the dust, we can trace a comet's activity back to larger heliocentric distances. Wide-field surveys can reveal faint comae in images taken to search for asteroids \citep{Bauer24}. The Palomar twilight survey, for example, used the Zwicky Transient Facility (ZTF) to find asteroids and comets at small solar elongations \citep{Aylo22,Twilight25}. The \textit{Tails} neural network flagged comet candidates in individual ZTF images \citep{Duev21,Twilight25}, including C/2022 E3 (ZTF) on nights following its discovery \citep{E324}.

Archival ZTF photometry suggests that the interstellar comet 2I/Borisov was active beyond 6~au \citep{B220}. For 3I/ATLAS, the sunward extent of the coma constrained dust ejection speeds \citep{B325}, while \textit{JWST}/MIRI spectra revealed gases and amorphous silicate dust \citep{Bely26a,Bely26b}. Modeling the inner coma in \textit{Hubble Space Telescope} images placed upper limits on the radii of both nuclei \citep{Jewitt20,Jewitt25}. Postperihelion \textit{Hubble} and \textit{JWST}/MIRI observations further constrained 3I's radius \citep{Hui26,BD26}.

For C/2024 R4 (PANSTARRS, hereafter R4), the dust that traces earlier activity also obscures the nucleus. The angular resolution and wide field of the \textit{Nancy Grace Roman Space Telescope} (\textit{Roman}) let us constrain the dust model by resolving both the inner coma and the extended tail in a single exposure \citep{WFIref}.

Pan-STARRS discovered R4 on 2024 September 11 \citep{MPC24}. R4 reaches perihelion at 4.41 au on 2027 October 26 (JPL orbit solution 77). Nearly a year before perihelion, \textit{Roman} imaged R4 during commissioning. \citet{Cao26} independently reported the extended coma in these images.

Although the two \textit{Roman} exposures sample a single epoch, R4's tail contains grains released at different times. We model their distribution to infer how far from the Sun R4 was active and test whether water sublimation could lift the grains. The sunward extent of the coma provides a check on the inferred ejection speeds. We subtract the modeled coma to place an upper limit on the nucleus radius.

\section{Roman observations}\label{sec:obs}
\begin{figure*}[!t]
\centering
\includegraphics[width=.96\textwidth]{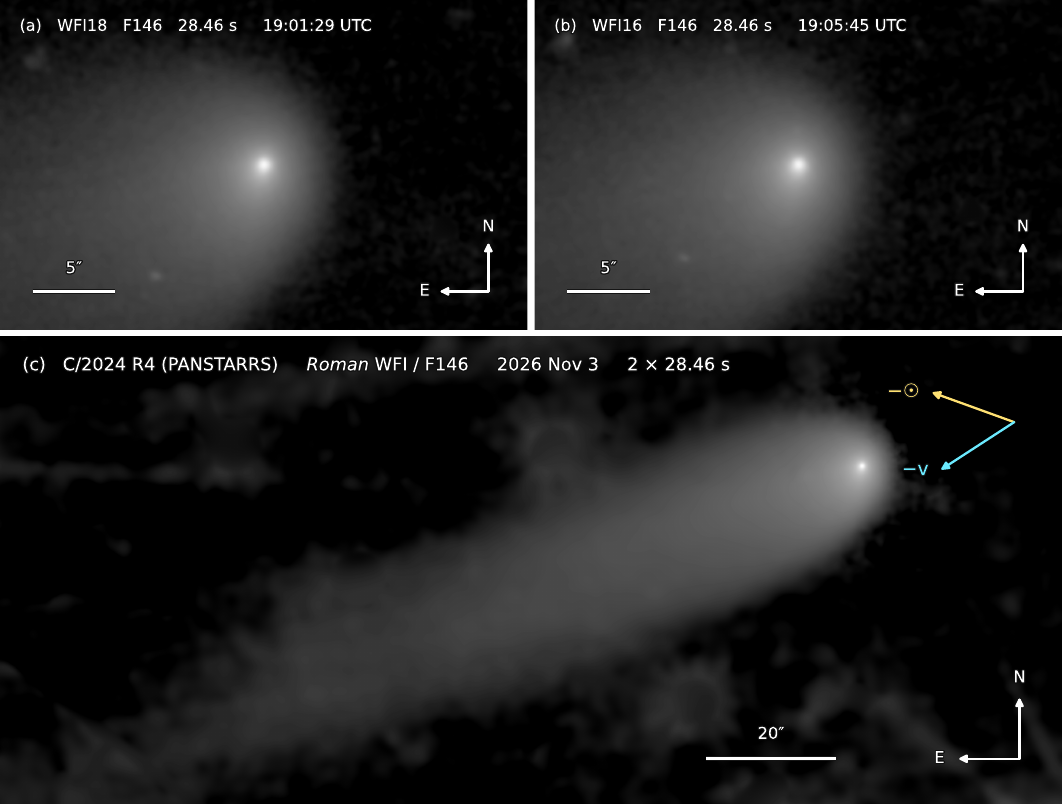}
\caption{R4 in F146 on 2026 November 3, north up and east left. (a,b) Sky- and star-subtracted exposures with a common stretch and labeled mid-exposure times. (c) Stack aligned on the brightness peak. Yellow and cyan arrows point away from the Sun and opposite R4's heliocentric velocity, respectively. The $5\as$ and $20\as$ bars span 18,700 and 74,700 km. For display we smoothed across masked stars and a diffraction spike in (c).}
\label{f:field}
\end{figure*}

We identified R4 in two of 14,364 public exposures from \textit{Roman}'s Wide Field Instrument (WFI), which covers 0.281 deg$^2$ with $0.11\as$ pixels \citep{WFIref}. On 2026 November 3 the 2.4 m telescope imaged the Kepler field through F146 (927--2000~nm) for program 1087 (PI Christina Hedges). The 28.5~s sidereally tracked exposures had midpoints of 19:01:29.4 UTC on WFI18 and 19:05:45.3 UTC on WFI16. We give paired measurements in this order.

For wavelength-independent dust reflectance, the CALSPEC solar spectrum and the two WFI responses give a mean effective wavelength of $\lambda_{\rm eff}=1361$~nm (Appendix~\ref{app:photometry}).

At the time of imaging, R4 was 5.27~au from the Sun and 5.15~au from \textit{Roman} at a phase angle of $11^\circ$ (JPL Horizons). \textit{Roman} viewed R4 from $9.1^\circ$ below its orbital plane at a scale of 3,740 km per arcsecond (411 km per pixel). The exposures sample a single epoch. In 256~s the brightness peak moved $1.14\as$ relative to 352 field sources, agreeing with the predicted motion to within $0.01\as$ in each coordinate.

In both images the peak lies $1.15\as$ northwest of the Horizons position. Light from the fan and tail shifts the centroid southeast toward Horizons as the aperture grows to $5\as$ (Appendix~\ref{app:reduction}). The same asymmetry could bias ground-based positions used to fit the orbit. After subtracting stars and a sky plane, we measured fluxes on native pixels about the peak. We repeated the annular photometry and fan measurements about the Horizons position. The southern fan curves into a southeast tail (\fref{f:field}). Perpendicular to the tail, the $3\sigma$ coma widths through the peak are $16.6\as$ and $17.9\as$, with a mean of $17.3\as$ (64,500 km).

We derived point-spread functions (PSFs) from 18 stars on WFI18 and 34 on WFI16. Trailing each PSF over R4's $0.128\as$ motion gave full widths at half maximum (FWHMs) of $0.206\as$ and $0.202\as$ (770 and 755 km).

\section{Monte Carlo dust modeling}\label{sec:models}

\begin{figure*}[!t]
\centering
\includegraphics[width=.965\textwidth]{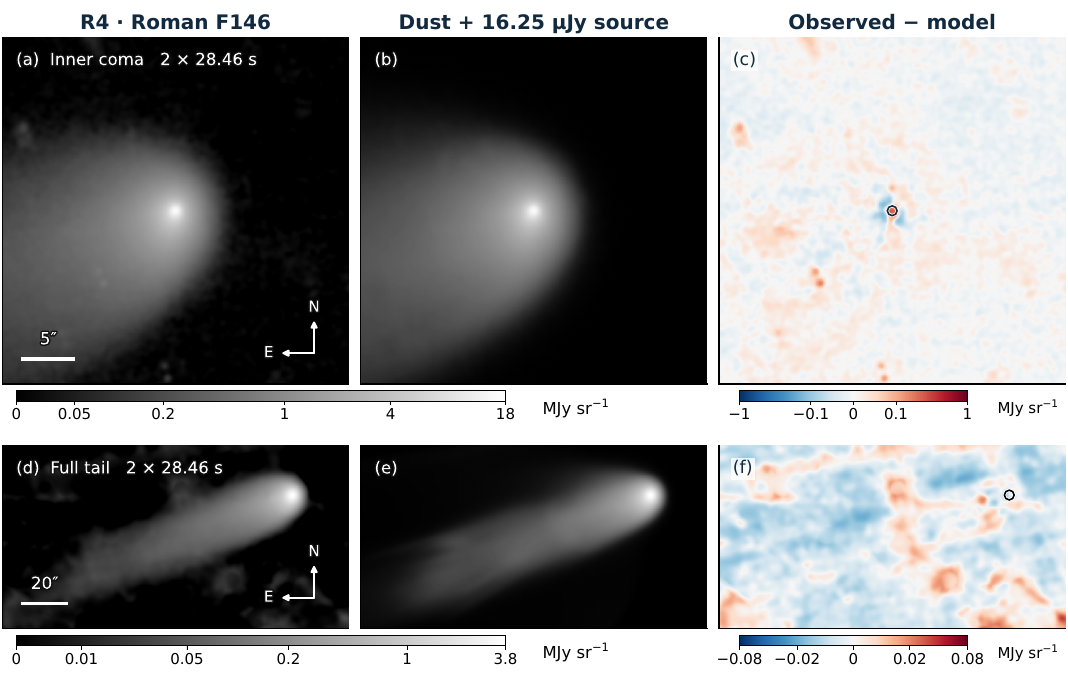}
\caption{Combined F146 images (left), Monte Carlo dust model plus point source (middle), and observed minus modeled brightness (right). The fields span $32\as\times32\as$ (a--c) and $148\as\times78\as$ (d--f), north up and east left. Circles mark the F146 peak in (c,f), with radius $0.45\as$ in (c) and enlarged for visibility in (f). Panels (d,f) include the field-source correction at $36\as$--$39\as$ (Appendix~\ref{sec:source}). Grayscale stretches match within rows. We matched sampling, weights, and smoothing before subtraction in linear units. Panel (e) uses Gaussian smoothing with $\sigma=1.25\as$. The signed asinh scales span $\pm1$ and $\pm0.08$ MJy sr$^{-1}$ in (c,f), respectively. Red marks excess observed light and blue excess model light.}
\label{f:maps}
\end{figure*}

We fitted a Monte Carlo dust model and a single unresolved source jointly to both exposures.

We measure position angles (PAs) east of north. After azimuthal median subtraction \citep{SL14}, the brightest sectors at $2\as$--$4\as$ lie at PAs $162^\circ$ and $166^\circ$ about the brightness peak, but $318^\circ$ and $326^\circ$ about the Horizons position. The apparent reversal arises because centering on Horizons places the bright inner coma northwest of the origin. At $16\as$--$20\as$ both centers give $106^\circ$ on each detector. From $20\as$ to $100\as$ the mean tail PA is $110.8^\circ$ (rms $0.8^\circ$), between the antisolar direction ($70.1^\circ$) and the negative heliocentric velocity vector ($123.0^\circ$). Glare limits the visible tail to $110\as$--$115\as$ ($4.2\times10^5$ km, \fref{f:maps}).

\subsection{Surface brightness and aperture photometry}\label{sec:afrho}

\begin{figure*}[t]
\centering
\includegraphics[width=.965\textwidth]{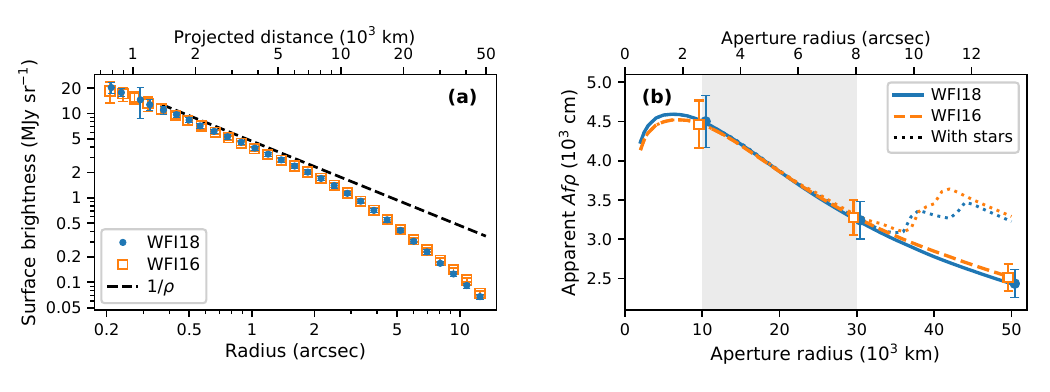}
\caption{Radial profiles on WFI18 (circles) and WFI16 (squares). (a) Mean F146 surface brightness and a $\rho^{-1}$ reference profile. (b) Apparent \afr\ with stars subtracted and retained (dotted). Shading marks the two annuli used to test steady outflow. Calibration errors are shared across radii.}
\label{f:afprofile}
\end{figure*}

Within 10,000 km ($2.68\as$) of the peak we measure 1.48 and 1.47 mJy, giving a mean apparent \afr\ of $4480\pm330$ cm \citep{AH84}. The surface brightness profile steepens outward. At 20,000 and 30,000 km, \afr\ falls to 3860 and 3260 cm, respectively (\fref{f:afprofile}).

Steady isotropic outflow at constant speed and conserved scattering area gives equal flux in annuli of equal width \citep{JM87}. To exclude the unresolved core, we compared the 10,000--20,000 and 20,000--30,000 km annuli. The outer annulus contains 38\% and 36\% less light on WFI18 and WFI16, respectively. The deficits persist with field stars retained (36\% and 34\%) and with apertures centered on the Horizons position (Equation~\ref{eq:afrho}, Appendix~\ref{app:photometry}).

\subsection{Dust release times and emission geometry}\label{sec:release}
A synchrone for grains released at zero speed 512 days before imaging fits the tail PAs with an rms residual of $0.8^\circ$ \citep{FP68}. A straight line fits equally well, so we used the tail width and brightness profile to constrain grain speeds and ages.

We integrated R4's orbit back to each release time, added the grain's velocity relative to R4 after escape, and propagated the grain under solar gravity and radiation pressure. We weighted trajectories by scattering area. In our first tests, all ages shared an emission axis and a size distribution $dN/da\propto a^{-q}$. We varied the release rate and the speed $v_{100}$ of $100~\mu$m grains, taking $v\propto a^{-1/2}$ (Appendix~\ref{app:dynamics}).

Steady emission gave a mean angular FWHM of $32.2^\circ$ at $20\as$--$80\as$, compared with the observed $24.2^\circ$. Varying only the production rate reduced the rms of the normalized WFI18 coma and tail residuals from 0.403 to 0.402. Slower ejection of older grains reduced it to 0.274, narrowed the tail to $21.1^\circ$, and reduced the brightness residuals in the withheld $80\as$--$100\as$ rings on both detectors. The best common-axis fit used $v_{100}=2.8$~\ms\ for the last 225 days and 1.0~\ms\ earlier, with $q=4$, $a=30$--3000~$\mu$m and PA $150^\circ$. The rms varied by less than 1\% for durations of 900--2400 days, leaving the onset unconstrained.

\begin{figure*}[t]
\centering
\includegraphics[width=.965\textwidth]{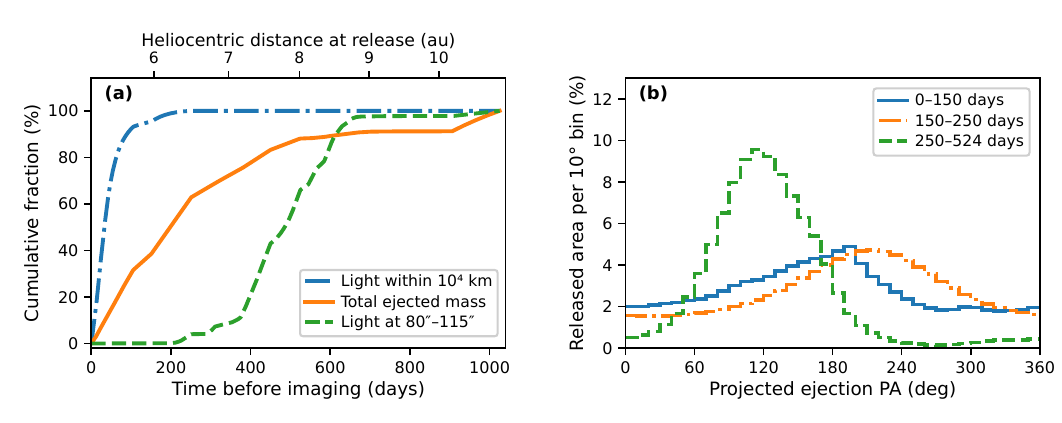}
\caption{Modeled dust release. (a) Cumulative fractions of dust light within 10,000 km and in an $8\as$-wide strip at $80\as$--$115\as$, and of total ejected mass. The upper axis gives heliocentric distance at release. (b) Projected launch PAs before deflection by radiation pressure, weighted by scattering area. Each distribution is normalized separately.}
\label{f:budget}
\end{figure*}

To fit both the fan and the narrow tail, we allowed grain sizes and launch directions to vary with release time (\fref{f:maps}, Table~\ref{tab:launch}). The 103 overlapping distributions describe the emission history without identifying individual events. In the model, grains released since 2026 June 6 supply 95\% of the dust light within 10,000 km and none in the $8\as$-wide strip at $80\as$--$115\as$. The light-weighted median grain age increases from 33 days in the aperture to 486 days in the strip (\fref{f:budget}). Grains released 364--615 days earlier at 7.14--8.57 au supply 80\% of the strip's light.

The area-weighted mean projected launch PA was $161.6^\circ$ for the last 150 days and $119^\circ$ for grains released 250--524 days before imaging. Grains launched southward account for 63\% of the recent scattering area and those launched into the sunward hemisphere for 49\%. Projection and radiation pressure alter the apparent direction. The inner fan's sensitivity to centering precludes locating a vent or inferring a rotation pole.

\subsection{Dust mass and mass-loss rate}\label{sec:mass}

Assigning all the light within 10,000 km to dust gives $p_{\rm d}\Phi(\alpha)C_{\rm d}=352\pm26$ km$^2$ (Appendix~\ref{app:photometry}). For reflectivity $p_{\rm d}\Phi(\alpha)=0.04$, the geometric cross section is $C_{\rm d}=8800\pm650$ km$^2$.

For a grain density of 1000 kg m$^{-3}$ and an area-weighted mean radius of $144~\mu$m, the aperture contains $(1.69\pm0.12)\times10^9$ kg of dust (Equation~\ref{eq:massdust}). Subtracting the full 16.25~\us\ point source (1.10\% of the flux, Section~\ref{sec:nucleus}) reduces this to $(1.68\pm0.12)\times10^9$ kg. The modeled mass released over 1026 days is $(8.00\pm0.59)\times10^9$ kg, including grains outside the field. These mass errors reflect photometry alone.

The modeled mean dust mass-loss rate rose from 95~kg~s$^{-1}$ during 2025 August 10--2026 February 26 to \mbox{$237\pm23\;{}^{+50}_{-20}$~kg~s$^{-1}$} in the 150 days before imaging. For this recent dust, the area-weighted median grain radius and ejection speed were \mbox{$107\pm7\;{}^{+31}_{-12}~\mu$m} and \mbox{$2.65\pm0.04\;{}^{+0.14}_{-0.33}$~\ms}. The first uncertainty is the formal error from spatial sampling and, for the rate, photometry. The second is the systematic spread across 11 fits within our 5\% tolerance (Appendix~\ref{app:budget}, \fref{f:spread}).

For a fixed scattering area and radii of 10--1000~$\mu$m, increasing $q$ from 3 to 4 reduces the inferred mass by a factor of 4.6. Halving the reflectivity doubles the mass.

\subsection{Dust speeds from the coma and tail}\label{sec:speed}

\begin{figure*}[t]
\centering
\includegraphics[width=.98\textwidth]{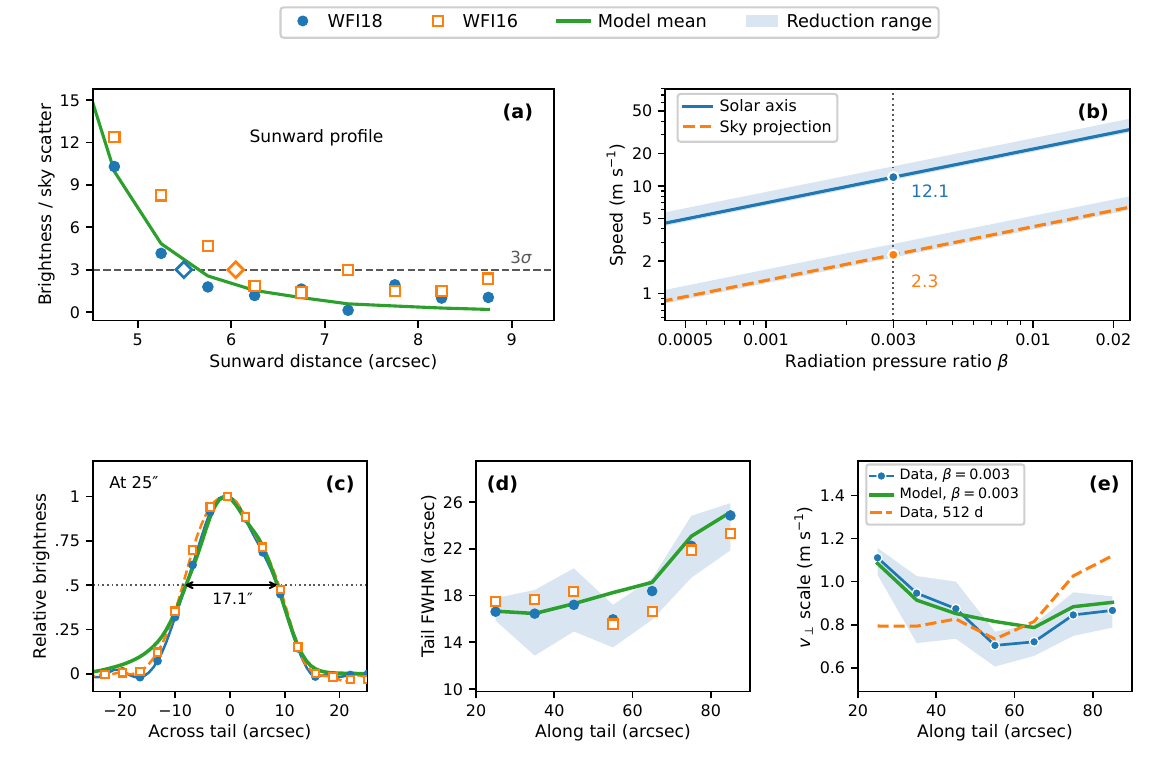}
\caption{Dust velocity constraints. (a) Sunward profiles with observed $3\sigma$ crossings (diamonds). (b) Speed along a fixed solar axis and its sky projection for turnaround at the mean crossing. Dots mark $\beta=0.003$. (c) Normalized transverse profiles at $25\as$ and mean FWHM. (d) Tail FWHM versus distance. (e) Speeds perpendicular to the orbital plane for fixed $\beta$ or age. Green curves average the two detector predictions. Shading shows the range from varying the sky and brightness threshold in (b) and the star and sky subtraction in (d,e).}
\label{f:speed}
\end{figure*}

The sunward extent of the coma and the transverse width of the tail probe different components of the ejection velocity after escape \citep{B325,N226,B326}. We measured both with identical masks and sampling in the data and model (\fref{f:speed}).

The mean sunward $3\sigma$ radius is $5.77\as$ (21,600 km) in the images and $5.65\as$ in the model. Near this contour, the modeled light-weighted median ejection speed is 3.53~\ms. A median launch angle of $72^\circ$ from the Sun allows a large projected displacement despite a median sunward component of only 1.05~\ms\ (\fref{f:orbit}b).

Interpreting $5.77\as$ as the turnaround distance for dust launched along a fixed solar axis gives 12.1~\ms\ at $\beta=0.003$, where $\beta$ is the ratio of radiation pressure to solar gravity. At a phase angle of $11^\circ$, only 19\% of the axial displacement projects onto the sky. The solar direction also rotates during flight. In the orbital calculation, a grain launched sunward at 12.1~\ms\ 83 days earlier reaches $5.77\as$ at PA $275.2^\circ$, outside the measured sector ($250.1^\circ\pm15^\circ$). The radius alone cannot determine the launch speed (\fref{f:orbit}a, Appendix~\ref{app:speed}).

Increasing the sunward component by 0.20~\ms\ for grains younger than 150 days matches the mean radius and raises the median sunward speed at the contour to 1.23~\ms. The change improves the WFI16 fit but worsens the WFI18 fit. The preferred shift varies with the brightness threshold (\fref{f:orbit}c,d), so the contour constrains the characteristic sunward speed to roughly 1~\ms.

At $\beta=0.003$, the seven tail FWHMs imply velocity half-widths perpendicular to the orbital plane of 0.70--1.11~\ms\ in the data and 0.79--1.08~\ms\ in the model (\fref{f:normal}a,b, Appendix~\ref{app:width}). Each strip contains grains of different ages and sizes. Within the observed half-maximum boundaries, the modeled light-weighted velocity dispersion perpendicular to the orbit is 0.83--1.16~\ms.

In six of seven strips, the model widths fall within the range of alternative reductions. At $55\as$ both detectors show a narrowing that the model misses. The prediction exceeds the measured width by 16\% ($18.3\as$ versus $15.8\as$). Reducing perpendicular speeds by 4\% lowers the rms width residual from $1.45\as$ to $1.24\as$ but makes the tail too narrow at $25\as$--$45\as$ (\fref{f:normal}c,d). The preferred speed reduction ranges from 0 to 9\% across the sky and star subtraction tests, so we retain the original launch velocities.

\section{Coma subtraction and nucleus radius}\label{sec:nucleus}

\begin{figure*}[p]
\centering
\includegraphics[width=.858\textwidth]{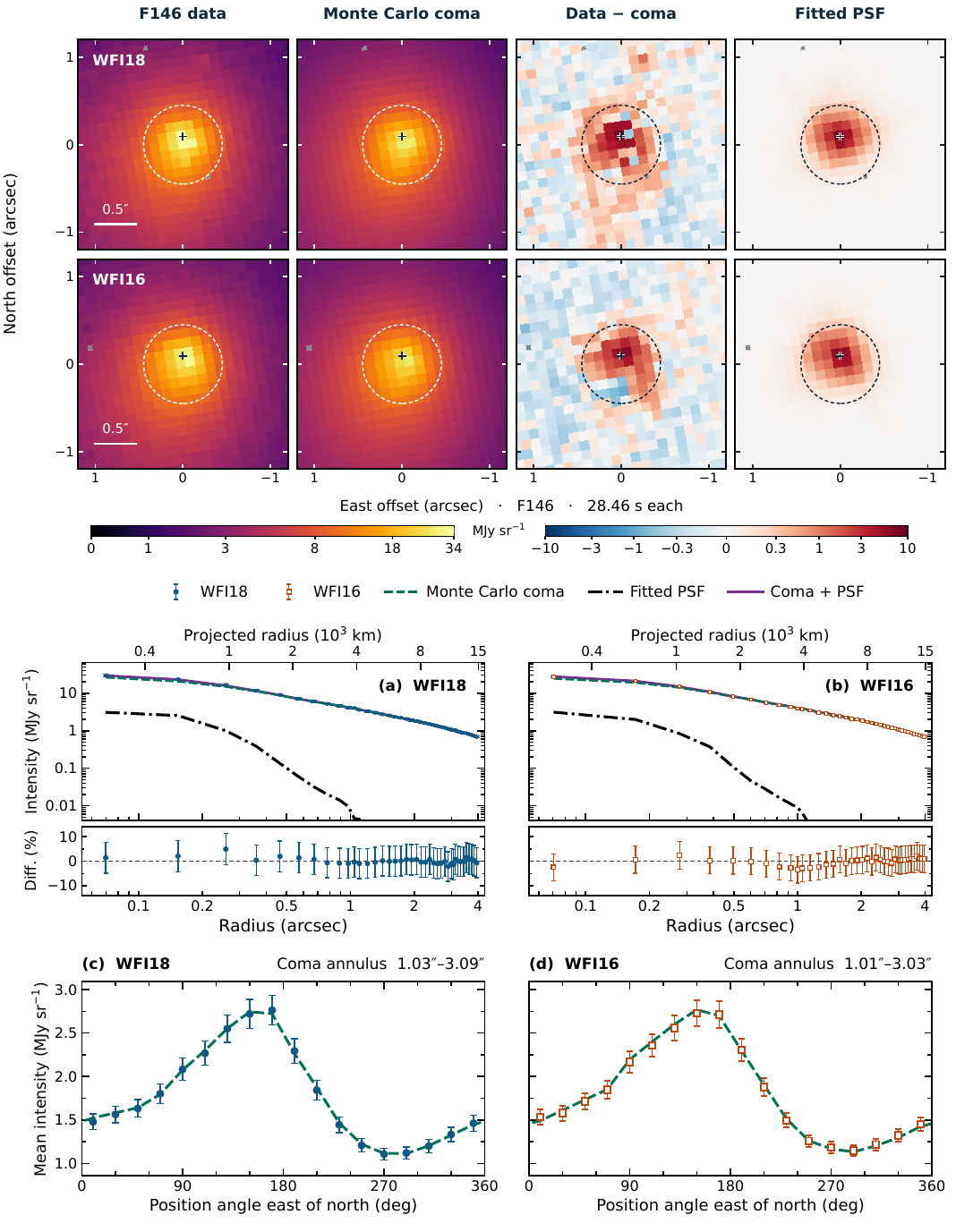}
\caption{Joint Monte Carlo fit to WFI18 and WFI16. The first two rows show the 28.46 s F146 image, the PSF-convolved coma, the image minus the coma, and the trailed stellar PSF scaled to 16.25~\us. Blue marks excess model light and gray marks missing pixels. Crosses mark the fitted source. Dashed circles have radius $0.45\as$ about the brightness peak. North is up and east is left. Panels (a,b) show mean intensities in one-pixel rings. Below each profile we plot the observed minus modeled intensity as a percentage of the coma-plus-PSF model. Panels (c,d) compare the image and modeled coma in $20^\circ$ sectors about the peak, measured east of north. The annuli span 5--15 stellar FWHMs ($1.03\as$--$3.09\as$ on WFI18 and $1.01\as$--$3.03\as$ on WFI16). The $1\sigma$ bars include pixel noise and a calibration error shared by all bins in each exposure. We hold the model fixed.}
\label{f:profiles}
\end{figure*}

We convolved the Monte Carlo coma from Section~\ref{sec:models} with each detector's trailed PSF and subtracted it from the corresponding image (\fref{f:profiles}). In both exposures, the model reproduces the broad maximum in coma brightness at PAs $140^\circ$--$180^\circ$ (\fref{f:profiles}c,d). Dust emitted over several days can lie within one resolution element. Dust contamination also affected the size estimate for fragment C of comet 73P/Schwassmann--Wachmann 3 \citep{GJ19}.

The fitted source lies $0.094\as$ north of the peak and contributes 16.25~\us\ (20.87 AB). Dust in the southern fan could shift the peak southward. Moving the origin $0.10\as$ north of the peak leaves both inner fan PAs unchanged (Section~\ref{sec:models}). We fixed the source position and flux in the final dust model. Assigning all this light to the nucleus gives an upper limit of $6.8^{+0.6}_{-0.4}$~km on its radius $R_{\rm N}$ for geometric albedo $p_{\rm N}=0.04$ and a phase coefficient of 0.04 mag deg$^{-1}$ \citep{Koko17}. The limit scales as $p_{\rm N}^{-1/2}$.

The formal uncertainty comes from 2,048 trials varying pixel noise, calibration, and solar flux. The central 68\% of limits spanned 6.4--7.4~km. Refitting the source and recent dust across the 11 models meeting our 5\% criterion gave a maximum systematic shift of $+0.3$~km (Appendices~\ref{app:joint} and~\ref{app:budget}).

With the point source removed and the residual constraints relaxed, recent dust replaced 99.4\% of the source flux. The rms residuals in the core rose by 2.2\% and 4.2\%. We therefore find no secure nucleus detection.

Radial coma subtraction constrained the nucleus sizes of 2I/Borisov \citep{B220} and P/2019 LD2 (ATLAS) \citep{LD221}. Appendix~\ref{app:radial} compares this method \citep{HL18,BD26} with our joint fit for R4.

\section{Physical constraints on the activity}\label{sec:thermal}

\subsection{Gas production and active area}

Observations of comet 67P/Churyumov--Gerasimenko indicate dust-to-gas mass ratios of order unity to several \citep{Rotundi15,Choukroun20}, while estimates for distant long-period comets span a wider range \citep{Grun01,deValBorro14,Yang21}. We therefore explore dust-to-gas mass ratios of $\delta=\dot M_{\rm d}/\dot M_{\rm g}=1$--5. For the inferred dust loss rate of 237 kg s$^{-1}$, this corresponds to a gas production rate of 47--237 kg s$^{-1}$. We tested whether H$_2$O, CO$_2$, or CO sublimation could supply this gas. At the nucleus radius upper limit of 6.8 km, a sphere has a surface area of 581 km$^2$.

\begin{table*}[t]
\centering
\caption{Ice coverage required by the inferred dust release history\label{tab:thermal}}
\footnotesize
\setlength{\tabcolsep}{3pt}
\begin{tabular*}{.96\textwidth}{@{\extracolsep{\fill}}rrrrrrr@{}}
\hline\hline
Age & $r_{\rm H}$ & $\langle\dot M_{\rm d}\rangle$ & $\langle\dot M_{\rm H_2O,full}\rangle$ & $f_{\rm H_2O}$ & $f_{\rm CO_2}$ & $f_{\rm CO}$ \\
(days) & (au) & (kg~s$^{-1}$) & (kg~s$^{-1}$) & & & \\
\hline
0--150    & 5.27--5.98   & 237 & 21.6 & 11.0 & 0.0292 & 0.0121 \\
150--250  & 5.98--6.50   & 226 & 3.32 & 68.2 & 0.0363 & 0.0143 \\
250--450  & 6.50--7.62   & 94.9 & 0.401 & 237 & 0.0208 & 0.00767 \\
450--524  & 7.62--8.05   & 60.5 & 0.0308 & $1.96\times10^3$ & 0.0178 & 0.00607 \\
524--906  & 8.05--10.26  & 7.50 & 0.00273 & $2.75\times10^3$ & 0.00341 & 0.00101 \\
906--1026 & 10.26--10.94 & 68.3 & $2.76\times10^{-5}$ & $2.47\times10^6$ & 0.0518 & 0.0126 \\
\hline
\end{tabular*}
\tablecomments{Age is time before imaging. Column 4 assumes complete water ice coverage. Each active fraction $f$ assumes a single species, $R_{\rm N}=6.8$ km, and $\delta=1$. The fractions scale as $\langle\dot M_{\rm d}\rangle/(\delta R_{\rm N}^2)$. Values above unity exceed the available area.}
\end{table*}

\begin{samepage}
On the dayside, where the cosine of the solar incidence angle is $\mu>0$, we solved the local energy balance \citep[Equation~(7)]{Jewitt19} with the Hertz--Knudsen sublimation law \citep[Equation~(2)]{Grundy24},
\begin{align}
\frac{(1-A_{\rm B})S_\odot\mu}{r_{\rm H}^2}
 &=\epsilon\sigma T^4+LZ, \label{eq:thermal}\\
Z&=P_0\exp(-B/T)\sqrt{\frac{M}{2\pi\mathcal{R}T}}. \label{eq:flux}
\end{align}
\end{samepage}
\noindent Here $Z$ is the mass flux into vacuum, $M$ the molar mass, $\mathcal R$ the gas constant, and $L=\mathcal R B/M$ the latent heat per unit mass. We used $S_\odot=1361$ W m$^{-2}$, $r_{\rm H}$ in au, Bond albedo $A_{\rm B}=0.04$, and emissivity $\epsilon=0.9$. The vapor pressure coefficients come from \citet{Prialnik04} for H$_2$O and CO$_2$ and the constant latent heat fit of \citet[Table~1]{Grundy24} for $\alpha$-CO. We assumed unit sublimation efficiency and neglected conduction, mantling, and nightside emission.

For uniformly distributed ice, the mean flux over a sphere is $\bar Z=\tfrac12\int_0^1 Z(\mu)\,d\mu$. Averaging over each release interval gives the required active area and surface fraction \citep[Equation~(8)]{Jewitt19},
\begin{equation}
 A_{\rm ice}=\frac{\langle\dot M_{\rm d}\rangle}{\delta\langle\bar Z\rangle},
 \qquad f=\frac{A_{\rm ice}}{4\pi R_{\rm N}^2}.
 \label{eq:fice}
\end{equation}
Complete water ice coverage would yield 47 kg s$^{-1}$ at 5.27 au but only 21.6 kg s$^{-1}$ averaged over the preceding 150 days (Table~\ref{tab:thermal}). For $\delta=1$, sustaining the inferred dust loss over this interval requires 6370 km$^2$ of water ice, 11 times the available area, compared with 17.0 km$^2$ of CO$_2$ or 7.03 km$^2$ of CO.

Grains released 250--450 days before imaging at 6.50--7.62 au supply 39\% of the modeled light in the outer strip. Even for $\delta=5$, water sublimation requires 47 times the available area over that interval and 2.2 times the available area over the last 150 days. For $\delta=30$, near the upper end of the dust-to-CO mass ratios inferred for K2 \citep{Yang21}, water sublimation would require 37\% of the surface over the last 150 days but still 7.9 times the available area at 6.50--7.62 au. More reflective grains would reduce the inferred dust mass and allow water to contribute more near the observing epoch.

\subsection{Grain lifting and escape}

For a bulk density of 500 kg m$^{-3}$ and $R_{\rm N}=6.8$ km, surface gravity is $g=9.5\times10^{-4}$ m s$^{-2}$ and escape speed is $v_{\rm esc}=3.6$~\ms. Gas moving at $u=(8\mathcal R T/\pi M)^{1/2}$ exerts a drag force $\pi a^2Zu$ on a slow, loose grain for $C_D=1$ \citep[Equation~(9)]{Jewitt19}. Balancing drag against gravity gives a maximum grain radius of $3Zu/(4\rho_{\rm d}g)$. At 7.06 au the subsolar limits are $3.4~\mu$m for water, 6.2 mm for CO$_2$, and 11 mm for CO. Even at the subsolar point, water cannot lift grains of the modeled light-weighted median radius in the outer strip ($108~\mu$m).

Following \citet[Equations~(A3)--(A5)]{Jewitt14}, we integrated the radial drag work from the surface to infinity. Our force corresponds to $C_D=2$ in their convention. A grain of mass $m=4\pi\rho_{\rm d}a^3/3$ initially at rest requires work $m(v_{\rm esc}^2+v_\infty^2)/2$ to reach asymptotic speed $v_\infty$. The effective flow length is
\begin{equation}
 \ell_{\rm gas}=\frac{\int_0^\infty Zu\,dx}{(Zu)_0}
 =\frac{2\rho_{\rm d}a(v_{\rm esc}^2+v_\infty^2)}{3(Zu)_0},
 \label{eq:drag}
\end{equation}
where $x$ is height and $(Zu)_0$ is the surface momentum flux. At 5.27 au, accelerating a $100~\mu$m grain to 2.8~\ms\ after escape requires subsolar flow lengths of 2.5 km for water, 89 m for CO$_2$, and 54 m for CO. Even the largest momentum flux (0.026 Pa for CO) falls below the illustrative cohesive strength of 1.5 Pa for such grains \citep{Jewitt19}. How the grains detach remains unresolved.

Crystallization of amorphous water ice could release trapped gas. The timescale $\tau=9.54\times10^{-14}\exp(5370/T)$ s \citep{Prialnik04} increases from about 150 to 500 days as the temperature drops from 116 to 113 K. The images constrain neither the subsurface temperature nor the trapped gas abundance.

\section{Discussion}\label{sec:discuss}
At a single epoch, larger, slower grains released earlier can produce a tail nearly indistinguishable from that of smaller, faster grains released later. Increasing the youngest grains' flight times by 15\% in a joint refit raised the median grain radius to $138~\mu$m and the mean dust mass-loss rate to 286~kg s$^{-1}$ while lowering the median speed to 2.32~\ms\ (Appendix~\ref{app:budget}). Our systematic uncertainties span these correlated shifts but exclude changes in density and reflectivity.

\subsection{Comparison with other comets active at large distances}
Rising dust production can cause a decline in \afr\ with aperture radius even if grains retain their speed and scattering area. Younger dust in the inner coma then traces a higher production rate than older dust farther out. Grain acceleration can also shorten residence times, and sublimation of icy grains can reduce their scattering area. Our fitted model predicts 37\% less light in the outer annulus on both detectors, close to the observed 38\% and 36\% (Section~\ref{sec:afrho}). The model includes both time-dependent emission and radiation pressure, so this agreement does not isolate the contribution of rising production.

At 6.82 au, K2 showed changes in optical color, polarization, and surface brightness beyond $\sim$10,000 km \citep{Zhang22}. Its CO production at 6.72 au, $74\pm23$ kg s$^{-1}$ \citep{Yang21}, falls within the gas production range inferred for R4.

Near 6 au, the dust brightness of 29P/Schwassmann--Wachmann 1 varies even when its CO production stays near the quiescent rate of $3\times10^{28}$ molecules s$^{-1}$ \citep{BM22}. C/2014 UN271 (Bernardinelli--Bernstein), with CO detected at 16.6 au \citep{Roth25}, has a diameter of $137\pm17$ km \citep{Lell22} and about 100 times the surface area of R4 at our radius limit.

P/2019 LD2 (ATLAS), with an estimated radius of 0.2--1.8 km at albedo 0.08, lost $\sim$6 kg s$^{-1}$ of dust in 2019 \citep{LD221}. Months of optical monitoring constrained that rate. R4's estimate depends on grain residence times inferred from a single epoch.

\subsection{Monitoring distant comets with Roman}
ZTF and the Vera C. Rubin Observatory can track a comet's optical brightness as it approaches the Sun \citep{Rubin20,Twilight25}. Sensitive near-infrared images from \textit{Roman} complement these light curves by resolving the dust distribution from the inner coma to the outer tail \citep{WFIref}. In our model of R4, grains released at 7--9~au account for most of the outer tail light.

R4's motion revealed field sources (Appendix~\ref{sec:source}). At 2.8~\ms\ in the sky plane, dust travels one resolution element (760 km) in three days. A revisit then could test whether the central excess expands. A second viewing angle could separate speed from projection, as for 2I and 3I \citep{BL20,B326}.

We simulated four \textit{Roman} surveys for 905 comets cataloged as of 2026 December 15 \citep{JPL26,Surveys26}. Treating each comet as an unresolved source, we predict that 64--69 would reach $5\sigma$ beyond 5~au over five years. Of these, 20--27 would be detectable on distinct days and 17--23 at least 30 days apart. The ranges compare two ways of scheduling the Medium tier of the High-Latitude Wide-Area Survey (Appendix~\ref{app:yield}, \fref{f:yield}). These estimates are optimistic because extended emission and crowded fields reduce sensitivity.

The Wide tier lies entirely within the Vera C. Rubin Observatory's Legacy Survey of Space and Time footprint \citep{Surveys26}. Rubin may discover long-period comets earlier and farther from the Sun than previous surveys \citep{Rubin20,Inno25}. Orbits derived from the optical data guide searches for activity in \textit{Roman} images taken before discovery. If surveys discover 283 more comets with orbits and brightnesses like those in our 2020--2025 sample, \textit{Roman} could detect 92--105 distinct comets beyond 5~au over five years, including 24--34 on dates at least 30 days apart (Appendix~\ref{app:yield}, Table~\ref{tab:future}).

Long-period comets arrive from the Oort cloud, and those returning to the inner solar system may have lost some of their most volatile ices \citep{VND19}. Repeated observations could test whether activity begins farther from the Sun on a comet's first passage than on subsequent returns.

\section{Conclusions}\label{sec:conclusions}
Most of R4's modeled outer tail light comes from dust released at 7--9~au, where water sublimation cannot sustain the inferred dust loss for the adopted grain properties. We favor CO$_2$ or CO sublimation, although F146 imaging alone cannot identify the gas. In the 150 days before imaging, R4 lost dust at a mean rate of \mbox{$237\pm23\;{}^{+50}_{-20}$~kg~s$^{-1}$} (formal and systematic uncertainties, respectively). This interval accounts for 38\% of the $8.0\times10^9$~kg of dust released in the model.

Assigning all the unresolved light to the nucleus gives a radius upper limit of $6.8^{+0.6}_{-0.4}$~km for a geometric albedo of 0.04. The quoted uncertainty is formal. The largest systematic shift across the joint fits is $+0.3$~km. With looser constraints on the residuals, recent dust can account for nearly all the unresolved light.

The decline in \afr\ and the narrowing of the tail at PA $111^\circ$ favor prolonged emission with less transverse spreading of older grains. Near the sunward edge of the coma, the median modeled velocity component toward the Sun is about 1~\ms. For $\beta=0.003$, the tail widths imply a similar velocity scale perpendicular to the orbital plane.

Over five years, \textit{Roman} could detect $\sim$100 comets beyond 5~au, including future discoveries, with repeat observations of $\sim$30 at least 30 days apart. Combining ZTF and Rubin light curves with repeated \textit{Roman} measurements of phase-corrected \afr\ in a fixed physical aperture could test whether the rise in dust production inferred for R4 is typical of inbound comets.

\begin{acknowledgments}
This project began at the Boston Area Roman Rally, hosted by the Center for Astrophysics \textbar\ Harvard \& Smithsonian on 2026 December 14--18.
This work uses observations from the NASA \textit{Nancy Grace Roman Space Telescope}, supported by NASA's Science Mission Directorate. The Mikulski Archive for Space Telescopes at the Space Telescope Science Institute provided data from \textit{Roman} commissioning program 1087 (PI Christina Hedges) and calibration programs 1039, 1043 and 1063. The Association of Universities for Research in Astronomy, Inc.\ operates the institute for NASA under Roman contract NAS5-26555. We thank the Comet Observation Database (COBS) and its contributing observers for the optical tail measurements, J.-G.~Bosch for the astrometry, the Gaia mission and its Data Processing and Analysis Consortium for Gaia DR3, and JPL for Horizons. We used Two Micron All Sky Survey (2MASS) data products from the University of Massachusetts and the Infrared Processing and Analysis Center at the California Institute of Technology, funded by NASA and the National Science Foundation.
\end{acknowledgments}

\noindent\textit{Data availability.}
The F146 Level 2 exposures from
\href{https://mast.stsci.edu/}{MAST} (program 1087) are
\href{https://stpubdata.s3.us-east-1.amazonaws.com/roman/public/1087/L2/r0108702036001001016_0001_wfi18_f146_cal.asdf}{\texttt{r0108702036001001016\_0001}} (WFI18) and
\href{https://stpubdata.s3.us-east-1.amazonaws.com/roman/public/1087/L2/r0108702036001001017_0002_wfi16_f146_cal.asdf}{\texttt{r0108702036001001017\_0002}} (WFI16).
We identified field sources in the accompanying Level~2 catalogs. The calibration tests used WFI lamp exposures from programs 1039 and 1063 and F146 catalogs from program 1043. We based the photometry on the \href{https://ssb.stsci.edu/trds/calspec/sun_reference_stis_002.fits}{CALSPEC solar spectrum} and \href{https://github.com/RomanSpaceTelescope/roman-technical-information/tree/14a9b0c98b0da723d0f2e4c6277956183c1fdd06/roman_technical_information/data/WideFieldInstrument/Imaging/EffectiveAreas}{version 8 detector responses}.

\noindent\textit{AI disclosure.}
OpenAI Codex assisted with literature searches, data retrieval, analysis code and tests, plotting, and manuscript preparation. We generated the figures with Matplotlib from measurements, fitted models, and simulated trajectories.

\facilities{Roman (WFI), Gaia, 2MASS}
\software{Astropy, NumPy, SciPy, Matplotlib, \texttt{romancal} 1.2.0, \href{https://ssd.jpl.nasa.gov/horizons/}{JPL Horizons}}

\appendix
\renewcommand*{\theHequation}{app.\Alph{section}.\arabic{equation}}
\restartappendixnumbering
\section{Photometry and field sources}\label{app:reduction}

For the two 28.462~s exposures, we used $r_{\rm H}=5.266$~au, $\Delta=5.151$~au, $\alpha=10.945^\circ$, and a projected scale of 3736~km per arcsecond. Over 255.901~s the peak moved $0.362\as$ west and $1.085\as$ south, compared with the Horizons prediction of $0.359\as$ west and $1.092\as$ south.

The STScI visit log identifies the November Kepler mosaic as CAR-916.6 despite the CAR-916.4 headers \citep{STScI26}. For Level~2 rates (\texttt{romancal} 1.2.0, \texttt{roman\_0104.pmap}) we rejected invalid, saturated, and hot pixels but retained valid rates flagged for ramp jumps. We fitted the sky at $30\as$--$99\as$ outside PAs $62^\circ$--$158^\circ$ and subtracted stars only beyond $1.8\as$.

After registering the images to Gaia DR3 \citep{Gaia23}, we iteratively recentered apertures of radius $2\as$--$10\as$ on the intensity centroid. At $5\as$, the offsets from Horizons fell to $0.072\as$ and $0.075\as$, consistent with coma bias \citep{Farnocchia16}. We chose this example after inspecting the offsets and cannot infer the apertures used by ground-based observers. Six Trevinca positions agree with Horizons to within $0.223\as$ \citep{Bosch26} but may have contributed to the orbit solution.

The mean tail PA was $110.84^\circ$ (rms $0.84^\circ$), compared with $70.11^\circ$ for the antisolar direction and $122.98^\circ$ for the negative heliocentric velocity. The 512-day synchrone gave an rms PA residual of $0.843^\circ$. We measured median brightness every $0.5\as$ across the tail in a $3\as$-wide strip through the peak at PA $20.84^\circ$. We estimated $\sigma$ from 136 matching sky apertures (Appendix~\ref{app:solar}). Each edge was the first interpolated $3\sigma$ crossing followed by two bins below threshold. The $3\sigma$ widths were $16.589\as$ and $17.944\as$, averaging $17.266\as$ (64,511 km). The mean width increased from $16.1\as$ at $5\sigma$ to $19.0\as$ at $2\sigma$.

\subsection{Flux scale}\label{app:photometry}
For projected radius $\rho$ and observer distance $\Delta$ in cm and $r_{\rm H}$ in au, we used the apparent scattering proxy \citep{AH84}
\begin{equation}
 \afr=\frac{4\Delta^2 r_{\rm H}^2}{\rho}
 \frac{F_\nu(<\rho)}{F_{\nu,\odot}} .
 \label{eq:afrho}
\end{equation}
The mean photon wavelengths are 1360.4 and 1362.4~nm on WFI18 and WFI16, respectively. Within 10,000~km the measured flux densities are 1.480 and 1.465~mJy. The F146 solar flux densities at 1 au are $2.166\times10^{14}$ and $2.163\times10^{14}$ Jy. Errors include pixel noise, sky subtraction, missing area, centering, calibration (6.15\% and 5.51\%), and solar flux (4\%). We assigned the larger error to the mean because the exposures share calibration uncertainties. Updating to \texttt{roman\_0105.pmap} \citep{CRDS105} left all 140 \afr\ values unchanged.

We integrated the observed and PSF-convolved dust images over the same pixels in the 10,000--20,000 and 20,000--30,000~km annuli. The fractional decrease in flux, $1-F_{\rm outer}/F_{\rm inner}$, was 38.0\% and 35.7\% in the data and 36.9\% and 36.8\% in the model.

If the October decontamination left negligible ice \citep{Terry26}, the lamp data imply ice thicknesses of 118 and 130~nm on November 3. Relative to October 27, the modeled response and weekly flats \citep{WFIice,WFIissues,Kruk26} suggest upward corrections to \afr\ of 1.21\% and 1.15\%. Repeat stellar photometry suggests 1.47\% and 1.43\% \citep{WFIrepeat}. Field star fluxes were 0.976 and 0.992 times those predicted from Gaia and 2MASS photometry \citep{CK04,Gaia23,Skrutskie06}. We applied no correction because the wavelength dependence of the ice absorption remains uncertain.

\subsection{Contamination}\label{sec:source}
On WFI18, sources A, B, and C at (east, north) offsets of $(+6.04,-6.88)$, $(+13.69,+6.57)$, and $(+9.65,-1.86)$ arcsec from the peak moved with the field. A and B leave compact pairs in \fref{f:maps}c. The wings of C overlap the eastern coma. Removing two sources at $36\as$--$39\as$ reduced the rms of the southern strip medians by 37\%. An extended source at $93.8\as$ contributes to the excess at $90\as$--$95\as$. Only WFI18 retained a distinct peak after alternative halo subtraction. Six optical tail PAs within 48 hours of imaging spanned $109^\circ$--$117^\circ$ \citep{COBS26}.

\subsection{Detectability of unresolved comets}\label{app:yield}

We propagated 905 C/ and P/ comets observed since 2020 with total magnitude parameters $M_1$ and $K_1$ in the JPL Small-Body Database, excluding fragments \citep{JPL26}. We integrated their orbits with solar and planetary gravity using the DE430 ephemeris \citep{Folkner14}. From 2026 December 1 through 2031 November 30, we computed daily sky positions for an observer near Sun--Earth L2. We sampled the planned fields and observing windows of the High-Latitude Wide-Area Survey (HLWAS), Galactic Plane Survey and both time-domain surveys \citep{Surveys26}.

\begin{figure*}[!t]
\centering
\includegraphics[width=.98\textwidth]{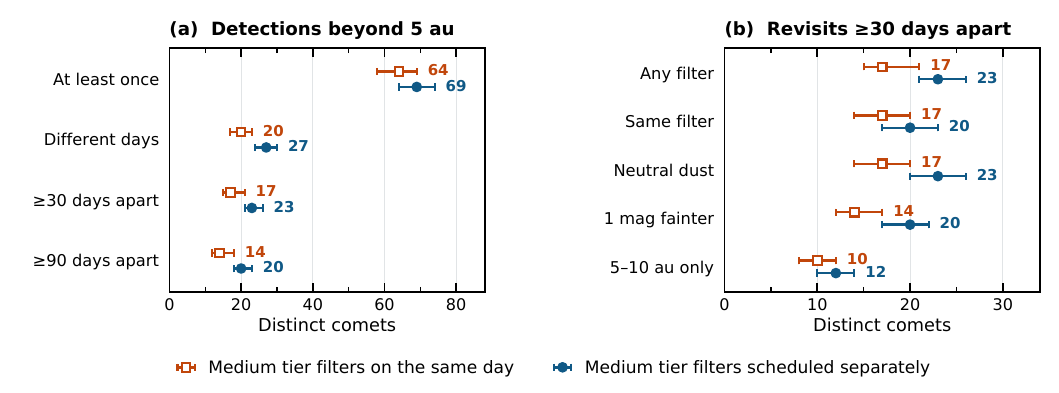}
\caption{Five-year forecast for known comets beyond 5~au, assuming unresolved sources. Squares and circles show median counts for two ways of scheduling the HLWAS Medium tier. Bars span the 16th--84th percentiles over 1,000 schedules per case. (a) Each comet counts once per row. Both detections in a pair must occur beyond 5~au. (b) Starting from any pair at least 30 days apart, we separately require the same filter, adopt solar colors, dim every comet by 1~mag, or restrict both detections to $5<r_{\rm H}\leq10$~au.}
\label{f:yield}
\end{figure*}

We simulated 1,000 schedules per case, with two passes per filter in the Wide and Medium tiers. For each Medium segment and roll angle we placed all three filters on one day or drew dates separately, assigning F158 the earliest. We included Deep and Ultra-Deep imaging, two Galactic plane epochs, the five-day high-latitude time series and ten bulge seasons sampled daily or every five days.

We used $T=M_1+5\log_{10}\Delta+K_1\log_{10}r_{\rm H}$, with distances in au \citep{JPL26}, to normalize the spectrum in Johnson $V$. We reddened the solar spectrum by 7\% per 100~nm from 0.55 to 1~$\mu$m and 2\% per 100~nm thereafter, guided by K2 and 67P \citep{Zhang22,Snodgrass16}. Integrating this spectrum over the WFI responses gave $m_{\rm AB}-T=-0.61$, $-0.62$ and $-0.58$~mag in F106, F129 and F158, respectively.

\begin{table}[!ht]
\centering
\caption{Selected single-exposure point-source limits\label{tab:visits}}
\footnotesize
\setlength{\tabcolsep}{3pt}
\begin{tabular*}{\columnwidth}{@{\extracolsep{\fill}}llrr@{}}
\hline\hline
Survey tier & Filter & Time (s) & $5\sigma$ (AB mag) \\
\hline
HLWAS Wide & F158 & 107 & 25.50 \\
HLWAS Medium & F106 & 107 & 25.60 \\
 & F129, F158 & 107 & 25.50 \\
HLWAS Deep & F146 & 294 & 26.80 \\
Galactic plane & F129 & 60 & 24.03 \\
 & F158 & 60 & 23.95 \\
High-latitude time series & F158 & 294 & 25.91 \\
Bulge time series & F146 & 66 & 25.34 \\
\hline
\end{tabular*}
\tablecomments{The last two limits are estimates from WFI sensitivities. We used all eight imaging filters across the surveys.}
\end{table}

We used the published single-frame limits \citep{Surveys26} and converted Galactic plane depths from Vega to AB magnitudes (Table~\ref{tab:visits}). For the time series we fitted the flux variance $A/t+B/t^2$ to the 57~s and 1~hr limits \citep{NASA26}. We rescaled the sky term for 1.5 and 4 times the minimum zodiacal light at high latitude and in the bulge, respectively, holding the thermal background fixed.

We multiplied the apparent angular speed by the exposure time to obtain the trail length $L$. We convolved a Gaussian PSF with a uniform line segment \citep{Veres12}. For $N_{\rm eff}$ noise pixels \citep{NASA26}, the dispersion is $\sigma=0.11\as\sqrt{N_{\rm eff}/(4\pi)}$. Integrating the squared profile for a matched filter in uniform noise gives the fraction of the squared signal-to-noise ratio retained after trailing,
\[
 f=2\int_0^1(1-u)\exp[-(Lu/2\sigma)^2]\,du .
\]
Here $u$ is the fractional time separation along the trail. We required $m_{\rm AB}\leq m_{5\sigma}+1.25\log_{10}f$ in a single exposure. We counted each comet once and measured the span between its first and last qualifying dates. Across all distances the two schedules gave medians of 137 and 153 comets. Restricting both dates to 5--10~au reduces the 30-day sample to 10--12, illustrating the sensitivity to activity extrapolated beyond 10~au.

\textit{Future discoveries.} We used 283 unnumbered comets (212 C/ and 71 P/) designated from 2020 December through 2025 November in the same JPL sample \citep{JPL26}. We used the 8th or 23rd of each month as a proxy for the designation date, following the half-month code \citep{IAU94}. For each template, we simulated one additional comet by advancing this date six years and shifting the perihelion epoch by the same interval. We retained the other orbital elements, $M_1$, and $K_1$, and propagated each orbit under solar gravity.

We applied the same detection criteria to both populations in each simulated schedule, including images taken before designation. We added the counts within each schedule before taking the median (Table~\ref{tab:future}). The combined medians can therefore differ from the sums of the individual medians.

\begin{table}[!ht]
\centering
\caption{Five-year comet counts beyond 5~au\label{tab:future}}
\footnotesize
\setlength{\tabcolsep}{3pt}
\begin{tabular*}{\columnwidth}{@{\extracolsep{\fill}}lcc@{}}
\hline\hline
Population & Same day & Independent dates \\
\hline
\multicolumn{3}{c}{At least one detection} \\
Cataloged & 64 (58--69) & 69 (64--74) \\
Future discoveries & 28 (24--32) & 35 (31--39) \\
Combined & 92 (85--97) & 105 (98--111) \\
\hline
\multicolumn{3}{c}{Detections at least 30 days apart} \\
Cataloged & 17 (15--21) & 23 (21--26) \\
Future discoveries & 6 (5--8) & 11 (9--13) \\
Combined & 24 (21--27) & 34 (30--38) \\
\hline
\end{tabular*}
\tablecomments{We scheduled the Medium tier filters together or independently. Entries give medians and 16th--84th percentiles over 1,000 schedules per case. Repeat detections can use different filters. Both must occur beyond 5~au.}
\end{table}

Using only images taken on or after designation reduced the number of additional comets from 28--35 to 11--16 and the number with 30-day repeats from 6--11 to 1--3. The simulation assumes that the number and brightness distribution of new comets match those of the historical sample. Rubin's deeper survey may yield a different population \citep{Inno25}.

\restartappendixnumbering
\section{Monte Carlo dust model and mass}\label{app:dynamics}

\begin{table*}[!t]
\centering
\caption{Adopted dust launch distributions\label{tab:launch}}
\footnotesize
\setlength{\tabcolsep}{3.0pt}
\begin{tabular*}{.98\textwidth}{@{\extracolsep{\fill}}lrrrrrrrrr@{}}
\hline\hline
Age & $N$ & $a$ & $q$ & $v_{100}$ & $\gamma$ & PA & $\kappa$ & $\sigma_{\ln v}$ & $F$\\
(d) & & ($\mu$m) & & (\ms) & & (deg) & & & (mJy)\\
\hline
0--105 & 1 & 71--537 & 4.10 & 2.81 & 0.50 & 2 & 0.57 & 0.09 & 0.904\\
0--150 & 1 & 24--66 & 3.13 & 1.59 & 0.50 & 119 & 0.99 & 0.32 & 0.494\\
0--150 & 1 & 46--157 & 4.10 & 2.99 & 0.50 & 198 & 3.41 & 0.09 & 0.323\\
9--150 & 1 & 83--205 & 2.74 & 2.92 & 0.50 & 162 & 1.10 & 0.23 & 1.229\\
40--87 & 1 & 34--64 & 2.79 & 1.99 & 0.50 & 194 & 68.49 & 0.34 & 0.052\\
150--250 & 1 & 52--324 & 3.61 & 1.78 & 0.50 & 179 & 0.23 & 0.45 & 1.119\\
150--250 & 1 & 20--226 & 3.03 & 2.57 & 0.50 & 217 & 1.29 & 0.12 & 1.237\\
250--450 & 1 & 30--300 & 3.00 & 1.55 & 0.50 & 120 & 3.00 & 0 & 1.536\\
450--524 & 1 & 102--226 & 4.16 & 1.55 & 0.50 & 120 & 3.00 & 0 & 0.288\\
906--1026 & 1 & 169--498 & 2.74 & 7.78 & 0.50 & --- & --- & 0 & 0.285\\
\hline
\multicolumn{10}{c}{Additional distributions grouped by age at the midpoint of each release interval}\\
\hline
$<150$ & 33 & 14--725 & 2.57--4.37 & 0.65--9.80 & 0.20--0.67 & 29.1--359.8 & 0.33--272.84 & 0.02--0.26 & 0.190\\
150--450 & 19 & 27--129 & 2.42--4.55 & 0.30--1.79 & 0.32--0.63 & 6--346 & 2.82--49.61 & 0.07--0.21 & 0.083\\
450--600 & 17 & 61--157 & 2.87--4.53 & 0.27--1.89 & 0.36--0.61 & 4--353 & 3.14--37.19 & 0.07--0.20 & 0.084\\
$\geq600$ & 24 & 134--254 & 2.74--4.61 & 0.28--2.18 & 0.39--0.65 & 4--281 & 1.87--68.74 & 0.05--0.26 & 0.131\\
\hline
\end{tabular*}
\tablecomments{Age is time before imaging. $F$ is the summed flux density of $N$ distributions before field selection. The first ten rows describe the parent distributions. For the oldest component, $v_{100}$ refers to 5.27 au. Emission across the sunlit hemisphere replaces the fixed axis and concentration. The last four rows give ranges for the additional distributions, with PA and $v_{100}$ evaluated at the interval midpoint.}
\end{table*}

We sampled grain age, size, direction, and speed with scrambled Sobol sequences. For radius $a$ in $\mu$m, we set $\beta=0.57/a$ and scaled solar gravity by $1-\beta$. At angle $\theta$ from the emission axis, the directional probability density scales as $\exp(\kappa\cos\theta)$. The median speed scales as $a^{-\gamma}$ with log-speed dispersion $\sigma_{\ln v}$. For the oldest component, production scales as $r_{\rm H}^{-5.8}$ \citep{KRL08}.

For a common emission axis, we fitted WFI18 fluxes in $20^\circ$ coma sectors at 10,000--50,000 km and $5^\circ$ tail sectors at $20\as$--$80\as$, subtracting each tail ring's mean brightness. We divided the residual norm by the data norm in each region and ranked fits by the rms of the two ratios. In the withheld $80\as$--$100\as$ rings, slower ejection of older grains reduced this ratio from 0.640 to 0.499 on WFI18 and from 0.826 to 0.635 on WFI16.

The two-speed model overpredicted the $110\as$--$115\as$ contrast by factors of 1.60 and 1.80 in the same detector order. We allowed size, speed, and direction to vary with age and adjusted older dust using axial and flanking strips. The northern edge remained too bright at $93\as$--$96\as$. We gave the detectors equal weight and combined normalized residuals in quadrature with weights of 0.50, 0.25, and 0.25 for the inner sectors, $20\as$--$80\as$ rings, and $80\as$--$115\as$ rings, respectively. Omitting the contaminated $90\as$--$100\as$ ring reduced the adopted outer model's error from 0.292 to 0.251.

\subsection{Dust mass and uncertainties}\label{app:budget}
For scattering area $C=\pi\rho\,\afr/[4p_{\rm d}\Phi(\alpha)]$ and spherical grains of density $\rho_{\rm d}$,
\begin{equation}
 M_{\rm d}=\frac{4}{3}\rho_{\rm d} C\,a_{\rm eff},\qquad
 a_{\rm eff}=\frac{\int a^3\,dN}{\int a^2\,dN}.
 \label{eq:massdust}
\end{equation}
Dividing $M_{\rm d}$ by the release duration gives the mean mass-loss rate. At fixed parameters, two realizations of 4,636,672 grains each agreed within 0.02\% in aperture and outer strip flux. For all grains released in the preceding 150 days, including those outside the field, we weighted the median radius and three-dimensional speed by scattering area. Equation~\ref{eq:massdust} uses the area-weighted \emph{mean} radius.

\begin{figure*}[!t]
\centering
\includegraphics[width=.91\textwidth]{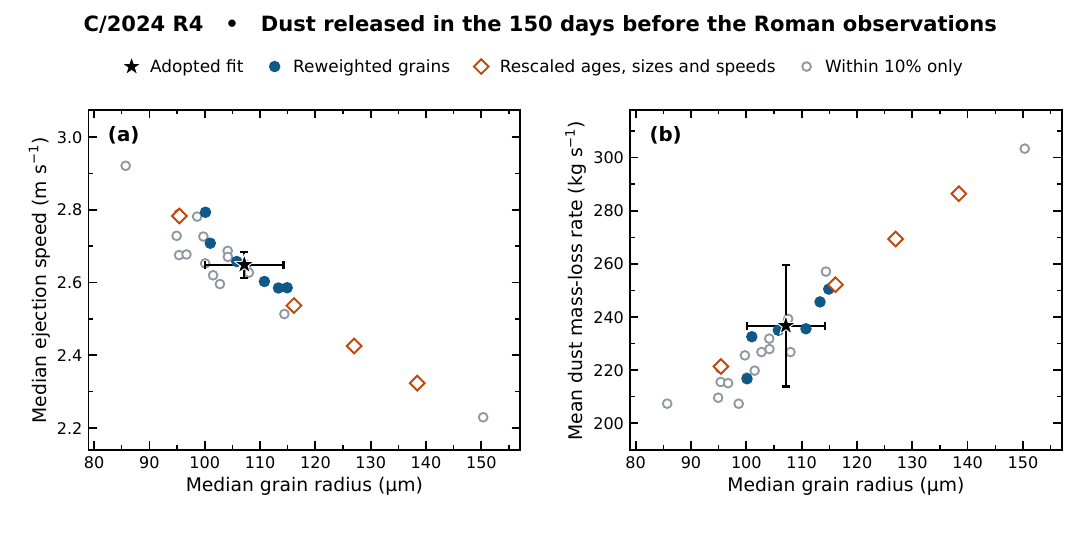}
\caption{Median ejection speed (a) and mean dust mass-loss rate (b) versus median grain radius. The star and bars show the adopted fit and formal errors. Blue circles and orange diamonds meet the 5\% criterion. Diamonds mark coupled changes in age, size, and speed. Gray circles pass only at 10\%.}
\label{f:spread}
\end{figure*}

\textit{Formal errors.} We refitted the first five distributions in Table~\ref{tab:launch} to the coma at 10,000--50,000 km, multiplying the particle weights by $(a/100~\mu{\rm m})^u[v/v_j(a)]^s$ for nominal speed $v_j(a)$ in distribution $j$. We varied the amplitudes, common exponents $u$ and $s$, and a sky offset per detector, holding release intervals and other components fixed.

We omitted one PA sector at a time from both exposures and took the largest jackknife standard error across three grids ($20^\circ$ sectors starting at $0^\circ$ or $10^\circ$, and $30^\circ$ sectors starting at $0^\circ$). The errors were $7.08~\mu$m in radius and 0.0355~\ms\ in speed. For the rate, the sampling and photometric errors combine in quadrature to give $\sqrt{14.8^2+17.4^2}\simeq23$~kg s$^{-1}$. Fitting the coma alone with all sectors gave 222--236~kg s$^{-1}$, 100--105~$\mu$m, and 2.73~\ms. The formal errors exclude these shifts.

\textit{Systematic uncertainties.} We compared 469 cases (\fref{f:spread}). For each alternative to the adopted fit we refitted the first seven amplitudes in Table~\ref{tab:launch} by nonnegative least squares, fixing the density, reflectivity, point source, and other 96 populations. One control varied only amplitudes. In 455 trials we also reweighted the first five populations, varying $q$ by up to 0.8, log speed by up to half its dispersion, and emission history and direction. The grid included common slopes $q=2.75$--4.5 and upper radius cutoffs of 150--400~$\mu$m.

In 12 other trials we rescaled flight time $t$, radius $a$, and velocity $\boldsymbol{v}$ for the first seven populations. The transformation
\[
 (t,a,\boldsymbol{v})\ \longrightarrow\ (ft,f^2a,\boldsymbol{v}/f)
\]
preserves $\boldsymbol{v}t$ and $\beta t^2$, the leading displacement terms at fixed solar gravity. We set $f=0.6$--1.4 for ages up to 120 days and varied $f$ linearly to unity at 250 days. After orbital propagation we reapplied the 150-day cut to the new ages.

For each region $i$ we compared data $\boldsymbol{d}_i$ with trial and adopted models $\boldsymbol{m}_i$ and $\boldsymbol{m}_{i,0}$ using the residual norm ratio
\[
 r_i=\frac{\|\boldsymbol{d}_i-\boldsymbol{m}_i\|_2}{\|\boldsymbol{d}_i-\boldsymbol{m}_{i,0}\|_2}.
\]
We scored the inner 10,000 km and the 10,000--50,000 km annulus on each detector, weighting rings equally after dividing sector means by the adopted model's rms brightness in each ring. The combined tail contributed $5^\circ$ sectors at $20\as$--$80\as$ and $80\as$--$115\as$, excluding $90\as$--$100\as$. The score was
\[
 S^2=\tfrac18\sum_{i=1}^{4}r_i^2+\tfrac14(r_5^2+r_6^2).
\]
In the joint fit we convolved changes in model brightness with a $0.205\as$ FWHM Gaussian PSF. We retained 38 cases within 10\% of the minimum $S$ with every $r_i\leq1.10$, including checks with rotated coma sectors and both particle realizations.

For each of these cases we convolved the brightness changes on a $0.04\as$ grid with each detector's stellar PSF. We refitted the amplitudes including native pixel residuals within $0.45\as$ of the photocenter on each detector. These two checks overlap the inner aperture and give $S_{\rm PSF}^2=[S^2+(r_7^2+r_8^2)/4]/1.5$. We required both scores within 5\% of their respective minima after refitting and $r_i\leq1.05$ in every region, including the rotated sectors, individual realizations, and native pixel checks.

Including the adopted model, 11 fits spanned 95--138~$\mu$m, 2.32--2.79~\ms, and 217--286~kg~s$^{-1}$. We calculated the shifts $x_0-\min x$ and $\max x-x_0$ from the adopted value $x_0$ before rounding. For example, the upper shift in mass-loss rate is $286.42-236.71\simeq50$~kg s$^{-1}$. These ranges have no assigned confidence level.

At 10\%, 27 of the 38 fits spanned 86--150~$\mu$m, 2.23--2.92~\ms, and 207--303~kg s$^{-1}$. No fit passed every check at 2\%.

\restartappendixnumbering
\section{Dust ejection speeds}\label{app:speed}

\subsection{Sunward extent and orbital geometry}\label{app:solar}

\begin{figure*}[!t]
\centering
\includegraphics[width=.98\textwidth]{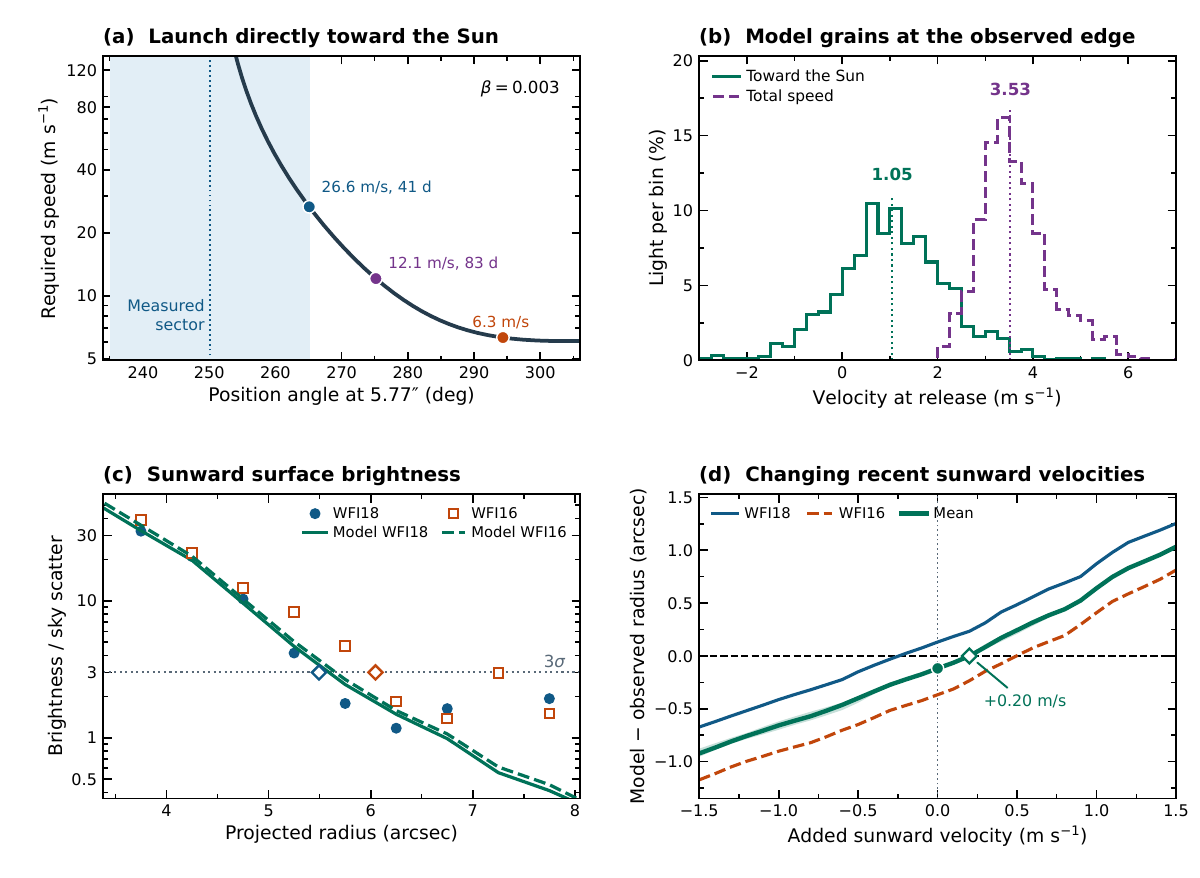}
\caption{Sunward ejection. (a) Launch speed along the instantaneous solar direction required to reach $5.77\as$ for each release time. Shading marks the observed sector. The orange point marks a grain's maximum projected separation. (b) Modeled light fractions in 0.25~\ms\ bins at $5.25\as$--$6.25\as$ in that sector, summed over grain sizes. Dotted lines mark medians. Negative velocities indicate antisunward launch. (c) Observed and modeled brightness profiles. Diamonds mark the observed $3\sigma$ crossings. (d) Model minus observed radius versus the shift in sunward velocity for grains aged $\leq150$ days. The circle marks the adopted velocities, the diamond the shift matching the mean radius. Shading spans the mean residuals from two independent pairs of Monte Carlo realizations.}
\label{f:orbit}
\end{figure*}

Within $15^\circ$ of solar PA $250.11^\circ$, we binned the median brightness in $0.5\as$ radial steps. We interpolated the first $3\sigma$ crossing with two consecutive bins below threshold, taking $\sigma$ from 136 matched sky apertures. The WFI18 and WFI16 radii were $5.49\as$ and $6.05\as$ in the data and $5.62\as$ and $5.68\as$ in the model (\fref{f:orbit}c).

For a grain launched along a fixed solar axis and decelerating at $\beta g_\odot$, the projected stopping distance $L$ gives \citep{JM87,Luu26,Ingebretsen27}
\begin{equation}
 v_{\rm ax}=\sqrt{\frac{2\beta g_\odot L}{\sin\alpha}},
 \qquad t_{\rm turn}=\frac{v_{\rm ax}}{\beta g_\odot}.
 \label{eq:turn}
\end{equation}
We took $L$ as the $3\sigma$ radius. For P/2026 N2, \citet{N226} used the deconvolved core half-width. At $g_\odot=2.138\times10^{-4}$ m s$^{-2}$ and $\beta=0.003$, the observed and modeled radii imply 12.07 and 11.95~\ms, respectively (\fref{f:speed}b). For $L=21{,}559$ km, the implied path length is 113,550 km, the sky-plane speed is 2.29~\ms, and $t_{\rm turn}=218$ days.

We integrated R4's orbit back to release, added the ejection velocity, and propagated the grain to the imaging epoch under solar gravity scaled by $1-\beta$. We projected each separation from R4 onto the sky using \textit{Roman}'s sightline at that epoch. Over 218 days the solar direction at R4 rotates by $19.3^\circ$. A grain launched sunward 218 days before imaging at 12.07~\ms\ would appear $19.2\as$ from R4 at PA $289.9^\circ$.

For $\beta=0.003$ and ages of 0.1--1800 days, we solved for the strictly sunward launch speed needed to reach $5.77\as$ (\fref{f:orbit}a). The minimum within the sector is 26.6~\ms\ at its boundary (41 days, PA $265.1^\circ$), where the projected separation still grows at 5.87~\ms. A turnaround at this radius requires 6.30~\ms\ at 205 days and PA $294.4^\circ$, outside the sector.

\begin{figure*}[!t]
\centering
\includegraphics[width=.98\textwidth]{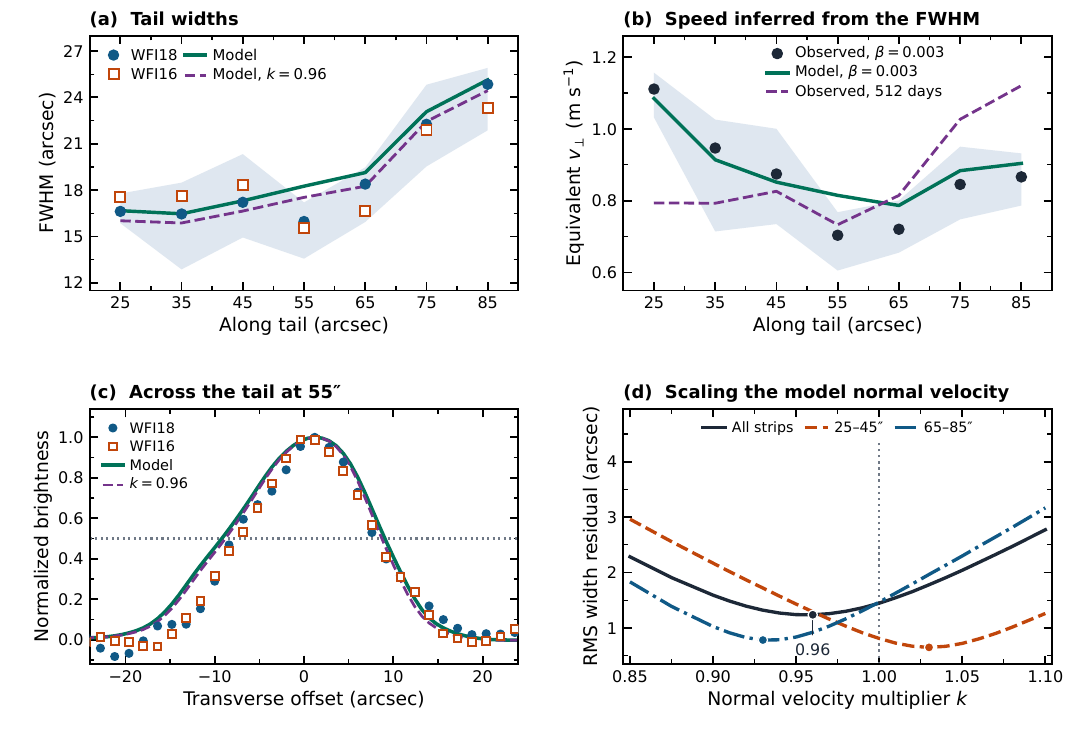}
\caption{Tail widths and velocities normal to R4's orbit. (a) Observed FWHMs and mean model widths before and after a 4\% reduction in normal velocities. (b) Velocity half-widths inferred from mean FWHMs at fixed $\beta$ or age. Shading in (a,b) spans four stellar treatments and five sky estimates per detector. The trials share pixels. In (b) the band applies to $\beta=0.003$. (c) Profiles at $55\as$ normalized to unit peak. Symbols show alternate bins, curves the mean model profiles, and the dotted line half maximum. (d) RMS width residual versus the normal velocity multiplier $k$. Dots mark minima and the vertical line marks the adopted velocities ($k=1$).}
\label{f:normal}
\end{figure*}

\subsection{Modeled sunward velocities}\label{app:velocity}
The sunward component after escape is $v_{\rm sun}=\boldsymbol{v}\cdot\hat{\boldsymbol{s}}$, where $\boldsymbol{v}$ is the velocity relative to R4 and $\hat{\boldsymbol{s}}$ points toward the Sun at release. Weighting by light at $5.25\as$--$6.25\as$ in the sector (\fref{f:orbit}b) gives a median age of 117 days and median $\beta$ of 0.0045. The 16th--84th percentiles of $v_{\rm sun}$ span 0.01--2.18~\ms. Grains launched away from the Sun supply 16\% of the light.

For $0.0027\leq\beta\leq0.0033$, the medians of $v_{\rm sun}$, total speed, and age are 0.96~\ms, 2.97~\ms, and 131 days. At this age, a grain with $\beta=0.003$ launched at 2.79~\ms\ and $70^\circ$ from the Sun ($v_{\rm sun}=0.96$~\ms) reaches $5.77\as$ at PA $250.11^\circ$. A launch at 2.95~\ms\ with $v_{\rm sun}=0$ can reach the same projected position.

For grains aged $\leq150$ days, we added a common offset to $v_{\rm sun}$ ranging from $-1.5$ to $+1.5$~\ms\ in 0.1~\ms\ steps, holding transverse velocities, ages, sizes, and scattering weights fixed. Quadratic interpolation between integrations at shifts of $-2$, 0, and $+2$~\ms\ gave the grain positions. We convolved the brightness difference with each detector's trailed stellar PSF and smoothed only the difference with a $0.10\as$ Gaussian ($1\sigma$) to reduce sampling noise. We added it to the native model image, remeasured the radius, and recomputed the median velocity of grains now in the annulus.

Matching the $3\sigma$ radii by interpolation requires shifts of $-0.24$ and $+0.50$~\ms\ on WFI18 and WFI16, respectively (\fref{f:orbit}d). A $+0.20$~\ms\ shift gives $5.73\as$ and $5.81\as$. The shifts matching the mean radius at $2\sigma$ and $5\sigma$ are $-0.06$ and $+0.29$~\ms, respectively.

\subsection{Ejection perpendicular to the orbital plane}\label{app:width}

At $55\as$, the mean model and observed widths were $18.25\as$ and $15.76\as$, respectively. Across seven $10\as$ strips centered at $25\as$--$85\as$ along PA $110.84^\circ$, we measured median brightness in $0.8\as$ bins. We interpolated the sky between flanks at offsets of $22\as$--$36\as$ and smoothed each profile with a Gaussian of $\sigma=1.2\as$. The width $W$ between the nearest half-maximum crossings on either side of the peak is $24.1\as$ at $85\as$. The Gaussian fit used for model selection gave $25.0\as$.

Following \citet{Jewitt14}, we propagated pairs of grains launched symmetrically at $\pm u\hat{\boldsymbol{n}}$ relative to R4, where $\hat{\boldsymbol{n}}$ is the orbital pole (projected PA $215.87^\circ$). At fixed $\beta$ we solved for $u$ and the two release ages $t_\pm$ at each strip center $s$ by requiring
\begin{equation}
 s_+(t_+,u)=s_-(t_-,u)=s,\quad |y_+-y_-|=W(s),
 \label{eq:width}
\end{equation}
where $s_\pm$ and $y_\pm$ are projected distances along and across the tail. We averaged widths over both detectors separately for data and model. At $\beta=0.003$, observed widths imply ages of 341--670 days. Scaling the separation for $\pm1$~\ms\ linearly to the measured width reproduces $u$ to within 0.02\% (\fref{f:speed}e). Fixing both ages at 512 days and solving for $\beta_\pm$ gives $u=0.73$--1.12~\ms\ (\fref{f:normal}b).

The width constrains only the separation of the two edges. At $85\as$ the predicted midpoint for $\beta=0.003$ misses the observed midpoint by $5.31\as$. In-plane motion also broadens the tail at our viewing latitude of $-9.08^\circ$. Grains with $0.0027\leq\beta\leq0.0033$ supply only 3.5--17.9\% of the modeled light between the observed crossings. For the dispersion in Section~\ref{sec:speed}, we included all sizes and measured deviations about the light-weighted mean of $\boldsymbol{v}\cdot\hat{\boldsymbol{n}}$ in each strip.

For the full population, we replaced each velocity by $\boldsymbol{v}+(k-1)(\boldsymbol{v}\cdot\hat{\boldsymbol{n}})\hat{\boldsymbol{n}}$ at fixed size, age, and weight. Four Monte Carlo realizations sampled 35 values of $k$ from 0 to 1.4. We convolved each brightness change with the detector's trailed stellar PSF, smoothed it with a $0.4\as$ Gaussian, and added it to the original model image before remeasuring $W$. Both this procedure and direct image reconstruction minimized the unweighted rms of the 14 width residuals at $k=0.96$. Even at $k=0$ the reconstructed widths span $5.5\as$--$9.1\as$.

The three innermost strips favor $k=1.03$ and the three outermost $k=0.93$ (\fref{f:normal}d). Omitting the $55\as$ strip gives $k=0.97$. The optimum ranges from 0.91 to 1.00 across 20 combinations of stellar and sky subtraction. Stellar PSF subtraction with sky measured on both flanks favors unity.

\restartappendixnumbering
\section{Coma subtraction and nucleus radius}\label{app:coma}

\begin{figure*}[!t]
\centering
\includegraphics[width=.82\textwidth]{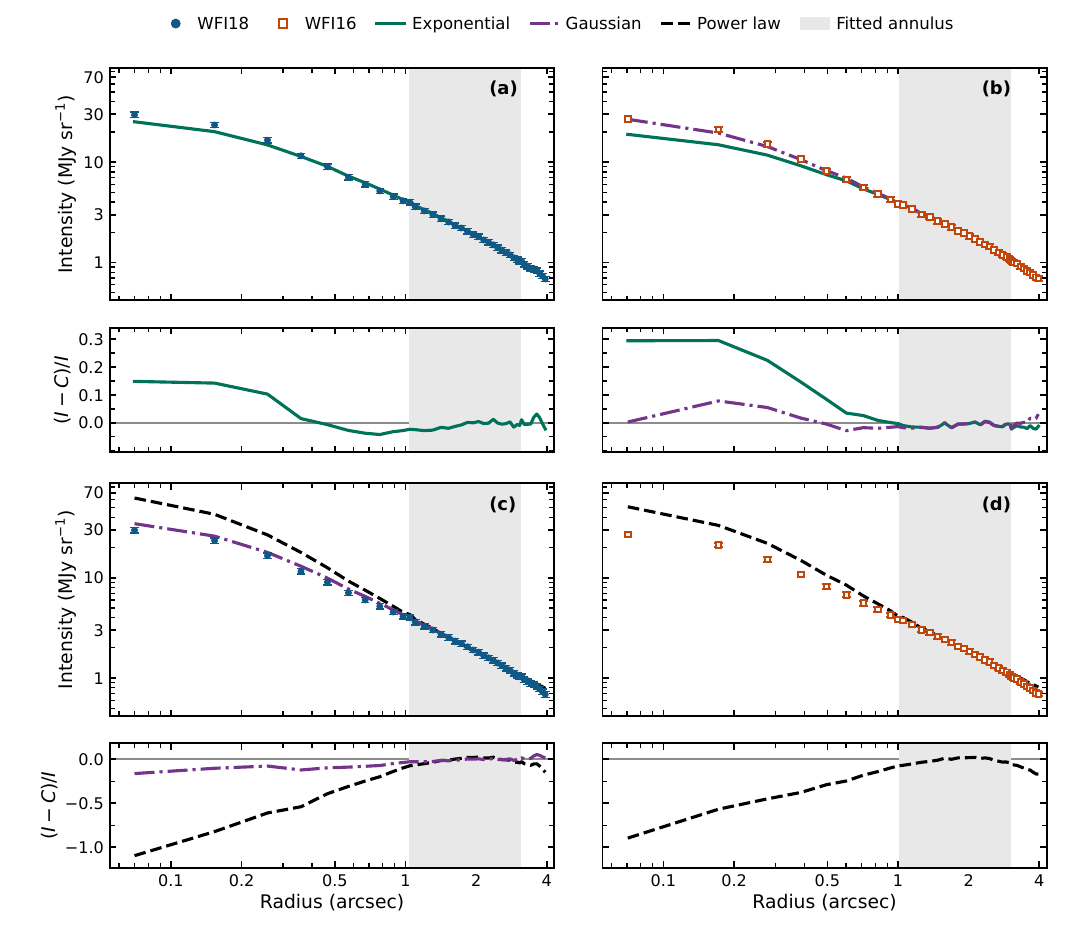}
\caption{WFI18 (left) and WFI16 (right) coma profiles. Panels (a,b) show exponential tapers and the WFI16 Gaussian taper. Panels (c,d) show untapered power laws and the WFI18 Gaussian taper. Shading marks the fitted annulus. Each residual $(I-C)/I$ compares the observed intensity $I$ with the convolved coma $C$ before point-source fitting. Errors include calibration uncertainty.}
\label{f:alternative}
\end{figure*}

\subsection{Monte Carlo coma and unresolved light}\label{app:joint}

We fitted 17 recent dust amplitudes jointly with the source flux (0--30~\us) and position ($\pm0.15\as$ per coordinate). At fixed flux and position we added three emission directions and refitted the last 14 days of dust release (\fref{f:maps}). The outer tail was unchanged. Within $0.45\as$ the residual rms fell from 1.179 to 1.152 MJy sr$^{-1}$ on WFI18 and from 0.748 to 0.680 MJy sr$^{-1}$ on WFI16. The Gaussian taper (Appendix~\ref{app:radial}) gave 1.47 MJy sr$^{-1}$ on the same 52 WFI16 pixels. The Monte Carlo fit allows more freedom in the inner coma and uses a different stellar PSF reconstruction.

The final residual constraints exclude zero source flux. With looser constraints, 17 dust components replaced 96\% of the source light. With 20 components the adjustable dust flux rose from 182.75 to 198.90~\us, replacing 99.4\% of the source flux. Neither test establishes a minimum nucleus flux.

To estimate the formal uncertainty we drew independent Gaussian noise from the error maps within $0.45\as$ and refitted the flux, position, and 17 dust amplitudes. Including 6.15\% shared calibration and 4\% solar flux uncertainties gave 16th and 84th percentiles of 6.43 and 7.35~km.

For each of the 11 dust models in Appendix~\ref{app:budget}, we replaced the random perturbation in pixel $i$ with $-\Delta C_i$, where $\Delta C_i$ is the trial minus the adopted coma brightness. We repeated the joint fit within $0.45\as$ of each peak under the original residual constraints. At fixed albedo and phase law, $R_{\rm N}\propto\sqrt{F_\nu}$. The limits spanned 6.80--7.09~km. The modified grain speed law gave the largest shift, $+0.29$~km. This maximum has no assigned confidence level. Selecting models at fixed source flux and enforcing constraints on the original images can narrow the range.

Fitting only the common flux at fixed position for each final coma gave limits of 6.68--7.05~km. We used all 59 WFI18 and 52 WFI16 pixels within $0.45\as$, weighting each detector by the inverse sum of its squared residuals in the adopted fit. The adopted coma gave 7.05~km because we had refined it at fixed source flux.

Increasing the penalty on dust amplitudes from 0.008 to 0.08 lowered the flux from 18.8 to 12.8~\us\ and the radius limit from 7.3 to 6.0~km. Withholding $r<0.20\as$ in a fixed-coma trial gave 30.0~\us\ (9.2~km) but overpredicted the withheld light by 16.5\% and 14.9\%.

\subsection{Radial coma profiles}\label{app:radial}

We fitted power laws with and without exponential or Gaussian tapers at $5w$--$15w$, where $w$ is the trailed stellar FWHM. Each fit used the same dipole and quadrupole terms \citep{BD26}. We tested each profile at $2w$--$5w$ (\fref{f:alternative}). We averaged 17 shifts of each PSF along R4's track. Within $0.333\as$ on WFI18 and $0.327\as$ on WFI16, we fitted a shifted unit-flux PSF $P_i$ to the signed residuals $D_i-C_i$. For data $D_i$, convolved coma $C_i$, and pixel errors $\sigma_i$, the fitted flux was
\begin{equation}
 \widehat F_\nu =
 \frac{\sum_i P_i(D_i-C_i)/\sigma_i^2}
      {\sum_i P_i^2/\sigma_i^2}.
\label{eq:psffit}\end{equation}
The untapered power law oversubtracted both cores. On WFI16, replacing the exponential taper with a Gaussian reduced the rms in the withheld annulus from 3.31 to 3.09 DN s$^{-1}$ and the flux from 45.7 to 18.3~\us\ (20.75 AB). The resulting radius limit was $7.2\pm0.7$~km. Reducing the outer fit radius from $15w$ to $10w$ reversed the sign of the Gaussian-taper flux. On WFI18 the exponential taper gave 22.2~\us\ and a limit of $7.9^{+1.0}_{-1.2}$~km.

We recovered 90--93\% of the injected flux in 72 trials per profile spanning 5--80~\us. Fitting an exponential taper to a simulated Gaussian-tapered coma with no nucleus gave spurious fluxes of 34.7 and 31.8~\us. A mismatched coma profile can therefore mimic a point source.

In 32,768 trials per exposure we perturbed the pixels using their error maps and refitted the coma, source position, and signed flux at fixed taper, PSF, and annulus. Including calibration and solar flux errors, the 16th--84th percentile ranges were 6.74--8.97~km on WFI18 and 6.48--7.89~km on WFI16. Both include the 6.8~km limit from the same images. Fixing the source at the joint position gave 7.8 and 5.9~km, respectively.

\end{document}